\documentclass[aps,prl,reprint,amsmath,amssymb,superscriptaddress,floatfix]{revtex4-2}
\usepackage[T1]{fontenc}
\usepackage{lmodern}
\usepackage{bm,graphicx,microtype,mathtools,xcolor,dsfont}
\usepackage[colorlinks=true,allcolors=blue]{hyperref}
\usepackage{orcidlink}
\usepackage{placeins}
\DeclareMathOperator{\Tr}{Tr}
\DeclareMathOperator{\ReOp}{Re}
\DeclareMathOperator{\ImOp}{Im}
\newcommand{\Lio}{\mathcal L}

\newcommand{\rss}{\hat\rho_{\rm ss}}
\makeatletter\newcommand*{\figurecaption}{\def\@captype{figure}\caption}\makeatother
\newcommand{\ks}[1]{\textcolor{blue}{#1}}

\usepackage{soul}
\soulregister{\cite}{7}\soulregister{\ref}{7}\soulregister{\eqref}{7}

\begin{document}
	
	\title{Bypassing slow metastable relaxation by shaping quantum fluctuations}
	
	\author{Kilian Seibold\,\orcidlink{0009-0001-4678-2066}}
	\email{seibold.kilian@gmail.com}
	\affiliation{Department of Physics, University of Konstanz, 78457 Konstanz, Germany}
	
	\author{Sayak Ray\,\orcidlink{0000-0003-3944-6715}}
	\email{sayak@phys.au.dk}
	\affiliation{Department of Physics and Astronomy, Aarhus University, Ny Munkegade 120, DK-8000 Aarhus, Denmark}
	\affiliation{Physikalisches Institut, Universit\"at Bonn, Nussallee 12, 53115 Bonn, Germany}
	
	\date{\today}
	
    \begin{abstract}
        Near first-order dissipative phase transitions, rare switching between metastable phases can severely slow relaxation. We show that shaping initial quantum fluctuations can make these phases form directly with their stationary populations, bypassing slow relaxation without changing the switching rates. In the unbalanced open Dicke model, the basins of competing phases alternate in the two-dimensional unstable plane of the fully inverted configuration. This geometry makes phase selection sensitive to the shape of the fluctuations without shifting the mean initial configuration. At a tuned counter-rotating coupling, the inverted preparation relaxes on the fast time scale, whereas the initially closer atomic ground-state preparation remains limited by slow switching, realizing a strong Mpemba effect. Squeezing the initial cavity vacuum also eliminates slow relaxation at fixed system parameters. Parity symmetry suppresses the response linear in coherent displacements, giving rise to a quantum advantage: at fixed atomic inversion, the minimum initial photon number required for a small correction of the slow-mode amplitude scales quadratically with the correction for quantum states but linearly for classical states.
    \end{abstract}
	
	\maketitle
	
	Near dissipative phase transitions, relaxation often proceeds in two stages: metastable phases form quickly, and rare switching redistributes their populations on a much longer time scale~\cite{Macieszczak2016,Fink2017,Rodriguez2017,Fitzpatrick2017, Macieszczak2021,Abouelela2025}.
    This slow stage can be bypassed if the metastable phases form directly with their stationary populations, as shown in classical metastable systems~\cite{Kumar2020,Biswas2023Population}.
    Such a preparation eliminates the excitation of slow Liouvillian modes without changing their decay rates. This mechanism underlies the strong Mpemba effect, in which a state initially farther from stationarity relaxes exponentially faster~\cite{Lu2017,Klich2019,Ares2025}, recently observed in trapped ions~\cite{Zhang2025,Shapira2024}. 
    Various protocols have been proposed to exploit this effect for accelerating relaxation in open quantum systems~\cite{Carollo2021b,Kochsiek2022,Chen2026,Prodius2026,Seibold2026Operational,Hong2026Published,Moroder2024,Zhan2026Published,Solanki2026,Zhao2026}, including cat states and coupling ramps in the open Dicke model~\cite{Chen2026,Prodius2026}.

\begin{figure*}[t]
		\centering
		\includegraphics[width=\textwidth]{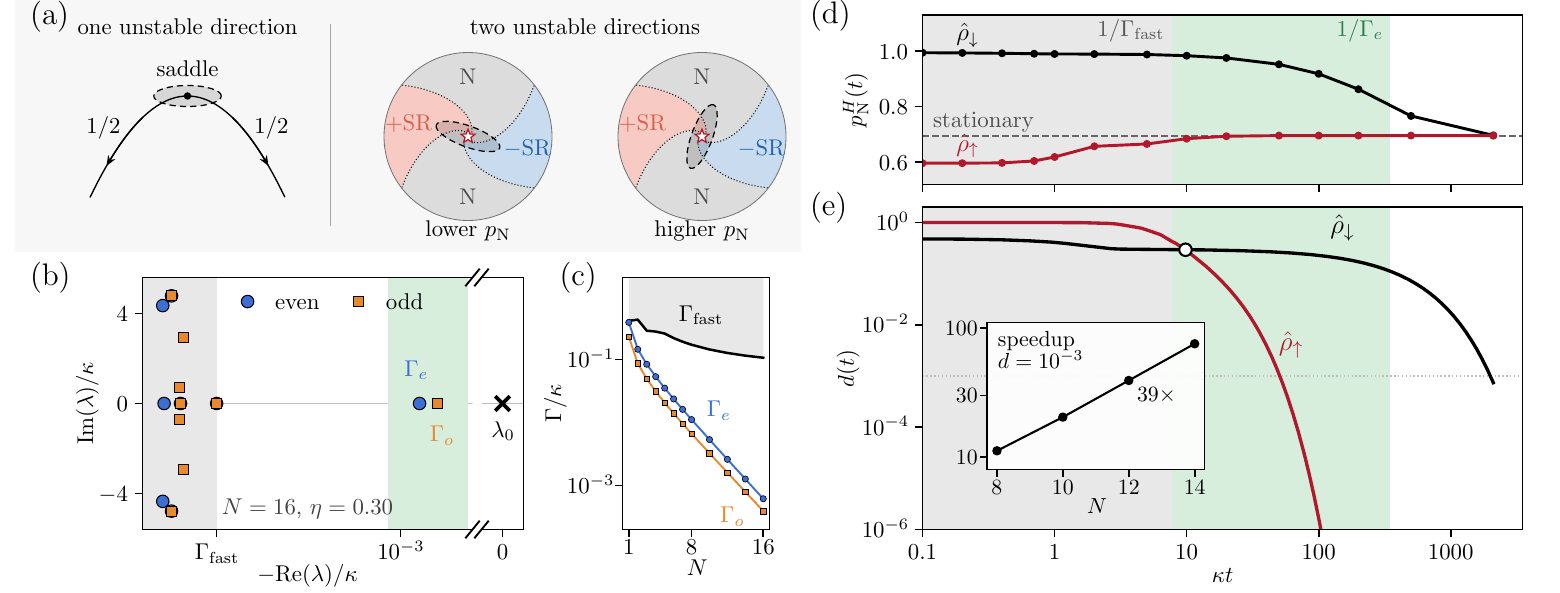}
		\caption{
        \textit{Metastability bypass in the unbalanced open Dicke model.}
        (a) Gaussian fluctuations centered on a saddle with one unstable direction populate the two outgoing branches equally, irrespective of their shape, to leading order in the noise. In the unstable plane of the fully inverted configuration (star), the basins of the normal ($\mathrm{N}$, grey) and superradiant ($+\mathrm{SR}$, red; $-\mathrm{SR}$, blue) phases alternate in four spiral sectors. Changing the orientation of the fluctuation ellipse controls $p_{\rm N}$ without shifting the mean configuration.
        (b) Parity-resolved Liouvillian spectrum at $N=16$ and $\eta=0.30$; green: slow sector; grey: fast sector.
        (c) Decay rates $\Gamma_o$, $\Gamma_e$, and $\Gamma_{\rm fast}$ versus $N$ at $\eta=0.30$.
        (d) Husimi weight $p_{\mathrm{N}}^H(t)$ of the normal-phase basin and
        (e) trace distance $d(t)$ from stationarity for the inverted ($\hat\rho_\uparrow$, red) and atomic ground-state ($\hat\rho_\downarrow$, black) preparations at $N=12$ and $\eta=\eta_M(12)=0.2968$.
        Grey shading: $t<1/\Gamma_{\rm fast}$; green shading: $1/\Gamma_{\rm fast}<t<1/\Gamma_e$; dotted line in (e): $d=10^{-3}$. Inset: relaxation speedup to $d=10^{-3}$ versus $N$ at $\eta_M(N)$.
        }
		\label{fig:concept}
	\end{figure*}

    In this Letter, we show that a strong Mpemba effect can be engineered through the shape of the initial quantum fluctuations alone. 
    TThe mechanism exploits the influence of semiclassical flow geometry 
    on quantum dynamics~\cite{Seibold2026Flow,Seibold2026Operational,Nowoczyn2026Escape}.
    For a saddle unstable along a single axis, Gaussian fluctuations centered on the saddle populate the two outgoing branches equally, irrespective of their shape, to leading order in the noise. In an unstable plane, however, several competing basins can meet at the same fixed point, and the shape of the fluctuations can determine the relative populations of the emerging phases. The unbalanced open Dicke model~\cite{Brandes2013,Ferri2021} realizes this geometry: around the configuration of a fully inverted atomic ensemble and an empty cavity, the basins of a normal and two superradiant phases alternate in four sectors of the unstable plane [Fig.~\ref{fig:concept}(a)]. By tuning the coupling or squeezing the initial cavity vacuum, we ensure that the competing phases attain their stationary populations directly after the fast relaxation stage, thereby bypassing slow relaxation. 
    While the initial phase populations can be understood semiclassically, the quantum advantage lies in the preparation: at fixed atomic inversion, squeezed cavity states require parametrically fewer photons than classical states to achieve a small adjustment of the phase populations, with a quadratic rather than linear scaling in the adjustment.
	
	\emph{Metastability and its bypass.}---We consider the unbalanced open Dicke model describing $N$ two-level atoms coupled to a cavity mode $\hat a$. In the collective spin picture, with $\hat J_\alpha=\tfrac12\sum_{i=1}^N\hat\sigma_i^\alpha$ ($\alpha=x,y,z$) and $\hat J_\pm=\hat J_x\pm i\hat J_y$, the Hamiltonian can be written in the maximal angular momentum sector $j=N/2$ as~\cite{Brandes2013}
	\begin{equation}
		\hat H={}\Omega\hat a^\dagger\hat a+\omega_0\hat J_z
		+\sum_{\pm}\frac{g_\pm}{\sqrt N}(\hat J_\pm\hat a+\hat J_\mp\hat a^\dagger)\ks{,} \label{eq:H}
	\end{equation}
	where $\Omega$ and $\omega_0$ are the cavity and atomic frequencies in the pump frame~\cite{Dimer2007,Baden2014}, and $g_+$ and $g_-=\eta g_+$ are the rotating and counter-rotating couplings; the model is unbalanced for $\eta\neq1$. In the presence of cavity photon loss at rate $\kappa$, the resulting dissipative dynamics is governed by the Lindblad master equation~\cite{Breuer2002},
	\begin{align}
		\partial_t\hat\rho={}&\Lio\hat\rho=-i[\hat H,\hat\rho]
		+\kappa\bigl(\hat a\hat\rho\hat a^\dagger
		-\tfrac12\{\hat a^\dagger\hat a,\hat\rho\}\bigr).
		\label{eq:model}
	\end{align}
	We set $\Omega=\omega_0=\kappa=1$ and $g_+=2$. In the semiclassical limit $N\gg 1$, the mean-field (MF) variables $\beta=\langle\hat a\rangle/\sqrt N$ and $s_\alpha=\langle\hat{J}_\alpha\rangle/N$, with $\sum_\alpha s_\alpha^2=1/4$, obey deterministic equations of motion, with $1/N$ being the effective Planck constant. Near $\eta=0.30$, the stable normal fixed point $\mathrm{N}$ ($\beta=0$, $s_z=-1/2$) coexists with two superradiant attractors $\pm\mathrm{SR}$ related by $\mathbb Z_2$ symmetry~\cite{Ray2022}.
	
	\begin{figure}[t]
		\centering
		\includegraphics[width=\columnwidth]{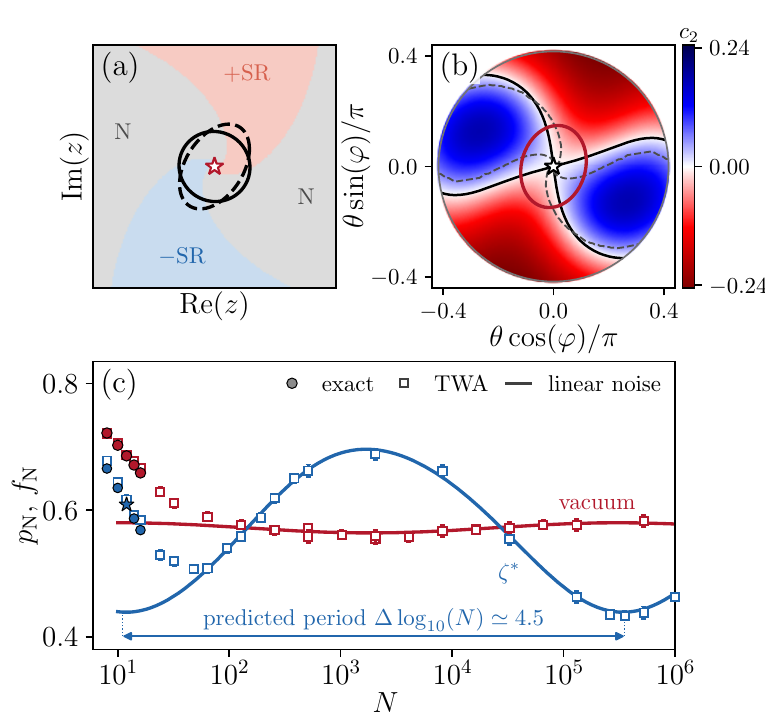}
		\caption{
        \textit{Geometric phase selection.}
        (a) Spiral basin sectors in the unstable plane (complex coordinate $z$) of the inverted configuration (star) at $\eta=0.30$, with the $1\sigma$ covariance ellipses of the Gaussian seed at $N=12$ for $\hat\rho_\uparrow$ (solid) and the cancelling squeeze $\zeta^*(12)$ (dashed).
        (b) Even-mode amplitude $c_2$ for spin-coherent preparations (cavity vacuum, $N=12$, $\eta=\eta_M(12)$) versus the polar angle $\theta$ from the inverted pole (star) and the spin azimuthal angle $\varphi$; solid black: $c_2=0$ contours, whose two branches intersect at the inverted pole; dashed grey: MF basin boundaries; red: $1\sigma$ spin fluctuation ellipse of $\hat\rho_\uparrow$.
        (c) Selected normal-phase population versus $N$ at $\eta=0.30$ for $\hat\rho_\uparrow$ (red) and fixed squeezing $\zeta^*(12)$ (blue): exact spectral weights $p_{\rm N}$ (filled symbols; star: $\zeta^*(12)$ at $N=12$, where $p_{\rm N}=\pi_{\rm N}$), TWA fractions $f_{\rm N}$ (open symbols with $2\sigma$ error bars), and linear-noise predictions $f_{\rm N}^{\rm lin}$ (curves); arrow: predicted period in $\log_{10}(N)$.
        }
		\label{fig:geometry}
	\end{figure}
	
    In the superoperator formalism, the Liouvillian $\mathcal L$ commutes with the parity superoperator $\mathcal P[\hat\rho]=\hat\Pi\hat\rho\hat\Pi^\dagger$, where $\hat\Pi=\exp(i\pi\hat N_{\rm ex})$ is the parity operator with excitation number $\hat N_{\rm ex}=\hat a^\dagger\hat a+\hat J_z+j$~\cite{Brandes2013}. 
    Parity is a weak symmetry~\cite{Minganti2018}, since $\hat\Pi\hat a\hat\Pi^\dagger=-\hat a$, implying that each emitted photon flips the parity of a quantum state. Consequently, Liouvillian eigenmodes can be classified into even (e) and odd (o) sectors.
    Diagonalizing $\Lio$ yields, in general, complex eigenvalues $\lambda_\nu$. Besides the unique stationary state $\rss$ ($\lambda_0=0$), we identify two isolated slow modes with real eigenvalues $\lambda_1$ and $\lambda_2$. Their corresponding decay rates $\Gamma_o=-\lambda_1$ and $\Gamma_e=-\lambda_2$ govern the equilibration of populations between $+\mathrm{SR}$ and $-\mathrm{SR}$ and between $\mathrm{N}$ and the $\pm\mathrm{SR}$ pair, respectively.
    These rates satisfy $\Gamma_o<\Gamma_e\ll\Gamma_{\rm fast}$, where $\Gamma_{\rm fast}=\min_{\nu>2}[-\ReOp(\lambda_\nu)]$ is the smallest decay rate in the fast sector [Figs.~\ref{fig:concept}(b) and \ref{fig:concept}(c)]. 
    The fast modes govern local relaxation toward the MF attractors, whereas the slow modes describe fluctuation-induced switching between them.
	
	The right and left eigenoperators (Hermitian) of $\Lio$ satisfy $\Lio\hat r_\nu=\lambda_\nu\hat r_\nu$ and $\Lio^\dagger\hat\ell_\nu=\lambda_\nu^*\hat\ell_\nu$, respectively, with $\rss=\hat r_0$ and $\hat\ell_0=\mathds 1$, and the biorthonormality condition $\Tr(\hat\ell_\nu^\dagger\hat r_{\nu'})=\delta_{\nu \nu'}$~\cite{Minganti2018}. The deviation of a time-evolved state $\hat\rho(t)$ from the stationary state $\rss$ can be decomposed as
	\begin{equation}
		\hat\rho(t)-\rss
		=c_1e^{-\Gamma_ot}\hat r_1
		+c_2e^{-\Gamma_et}\hat r_2+\hat R_f(t),
		\label{eq:slow_decomposition}
	\end{equation}
	where $c_{1,2}=\Tr(\hat\ell_{1,2}^\dagger\hat\rho_0)$ determine the amplitude of the slow modes for a given initial state $\hat\rho_0$, and $\hat R_f(t)$ contains the fast contributions. We normalize $\hat r_2$ such that $\|\hat r_2\|_1=2$, where $\|\hat A\|_1=\Tr(\sqrt{\hat A^\dagger\hat A})$ denotes the trace norm, and choose its overall sign such that $\Tr(\hat n\hat r_2)>0$, with $\hat n=\hat a^\dagger\hat a$. Since $\hat\ell_1$ is parity odd, any parity-invariant initial state yields $c_1=0$. The trace distance $d(t)=\tfrac12\|\hat\rho(t)-\rss\|_1$ then decays asymptotically as $|c_2|e^{-\Gamma_et}$ for $c_2\neq0$, and reaching a distance $d\ll|c_2|$ requires a relaxation time $T\simeq -\ln(d/|c_2|)/\Gamma_e$. 
    By additionally imposing $c_2=0$, the contributions of both slow modes are eliminated (without changing the Liouvillian spectrum), and relaxation is governed by the fast sector.
	
	The three metastable phases $a\in\{\mathrm{N},\pm\mathrm{SR}\}$ are represented by linearly independent states $\hat\sigma_a$, expressed as $\hat\sigma_a=\rss+c_1^a\hat r_1+c_2^a\hat r_2$ in terms of $\{\rss,\hat r_1,\hat r_2\}$ spanning the metastable manifold of $\Lio$, with $c_k^a=\Tr(\hat\ell_k^\dagger\hat\sigma_a)$~\cite{Macieszczak2016}.
    On intermediate timescales, $\Gamma_{\rm fast}^{-1}\ll t\ll\Gamma_e^{-1}$, following fast relaxation, the time-evolved density matrix can thus be approximated as $\hat\rho(t)\simeq\sum_a p_a(\hat\rho_0)\hat\sigma_a$.
    The corresponding dual operators $\hat D_a\in\operatorname{span}\{\mathds 1,\hat\ell_1,\hat\ell_2\}$, satisfying $\Tr(\hat D_a\hat\sigma_b)=\delta_{ab}$, determine the spectral weights $p_a(\hat\rho)=\Tr(\hat D_a\hat\rho)$, with steady-state values $\pi_a=p_a(\rss)$. 
    Physically, this decomposition describes a statistical mixture of the three metastable phases, with populations $p_a$, provided that the $\hat\sigma_a$ are positive semidefinite and the weights $p_a$ are nonnegative for any physical initial state~\cite{Macieszczak2021}. 

    Since parity leaves the $\mathrm{N}$ phase invariant and exchanges the $\pm\mathrm{SR}$ phases, a parity-invariant initial state satisfies $p_{+\mathrm{SR}}=p_{-\mathrm{SR}}$ and $c_1=0$. It then follows from Eq.~\eqref{eq:slow_decomposition} that $p_{\rm N}(\hat\rho(t))-\pi_{\rm N}=c_2\Tr(\hat D_{\rm N}\hat r_2)e^{-\Gamma_et}=[p_{\rm N}(\hat\rho_0)-\pi_{\rm N}]e^{-\Gamma_et}$. Since $\Tr(\hat D_{\rm N}\hat r_2)\neq0$, complete cancellation of the slow modes reduces to a single population-matching condition,
    \begin{equation}
    	p_{\rm N}(\hat\rho_0)=\pi_{\rm N}
    	\ \Longleftrightarrow\ c_2=0
    	\ \Longleftrightarrow
    	\mathcal P_{\rm slow}\hat\rho_0=\rss,
    	\label{eq:balance}
    \end{equation}
    where $\mathcal P_{\rm slow}=\sum_{k=0}^{2}\hat r_k\Tr(\hat\ell_k^\dagger\,\cdot\,)$ is the spectral projector onto the slow sector. This equivalence holds irrespective of whether the spectral weights admit a probabilistic interpretation.
	
    The fully inverted initial state $\hat\rho_\uparrow=|0;j,j\rangle\langle0;j,j|$, with all atoms excited and the cavity in vacuum, is parity invariant and satisfies Eq.~\eqref{eq:balance} at a particular coupling $\eta=\eta_M(N)$ [$\eta_M(12)=0.2968$]. To monitor the formation of the metastable phases, we introduce the Husimi weight independently of the left eigenoperators,
    \begin{equation}
    	p_{\rm N}^H(t)=\int_{\mathcal B_{\rm N}}d\mu\,Q(\beta,\theta,\varphi;t),
    \end{equation}
    where $Q(\beta,\theta,\varphi;t)=\langle\beta;\theta,\varphi|\hat\rho(t)|\beta;\theta,\varphi\rangle$ is the joint cavity-spin Husimi function, with $|\beta;\theta,\varphi\rangle=|\sqrt N\beta\rangle\otimes|\theta,\varphi\rangle$ denoting the product of cavity and spin coherent states, $d\mu$ is the corresponding coherent-state measure, and $\mathcal B_{\rm N}$ denotes the MF basin of attraction of the $\mathrm{N}$ phase~\cite{Husimi1940}. For $N=12$, $p_{\rm N}^H(t)$ remains within $0.01$ of its steady-state value $0.70$ for $\kappa t\geq20$, well before appreciable switching occurs ($\Gamma_e^{-1}\simeq350\,\kappa^{-1}$). In contrast, for the atomic ground-state preparation $\hat\rho_\downarrow=|0;j,-j\rangle\langle0;j,-j|$, it remains at $0.77$ even at $\kappa t=500$ [Fig.~\ref{fig:concept}(d)]. Despite being initially farther from the steady state [$d(0)\simeq1$ compared with $0.48$ for $\hat\rho_\downarrow$], the inverted preparation relaxes faster, with the trace-distance curves crossing at $\kappa t\simeq10$. It reaches $d=10^{-3}$ at $\kappa t=51$, compared with $1995$ for $\hat\rho_\downarrow$ [Fig.~\ref{fig:concept}(e)]. This strong {\it Mpemba effect} yields a $39$-fold acceleration, with the speedup growing approximately exponentially with system size $N$ [inset of Fig.~\ref{fig:concept}(e)].
	
    \emph{Fluctuation-driven phase selection.}---The metastable phase populations emerging from $\hat\rho_\uparrow$ are determined by fluctuations. Initial quantum fluctuations in the cavity quadratures and transverse spin components, together with vacuum noise associated with cavity loss, trigger departure from the unstable inverted MF fixed point, as in noise-triggered superradiance~\cite{Haake1979,Polder1979,Gross1982,Palma1990}. While a single bosonic mode with Hamiltonian MF dynamics and photon loss admits at most one unstable direction, coupling to the collective spin lifts this restriction: two of the four Jacobian eigenvalues at the inverted fixed point form a complex-conjugate pair $\lambda_u\pm i\omega_u$ with $\lambda_u>0$ (End Matter). The resulting two-dimensional unstable plane contains four alternating basin sectors leading to $\mathrm{N}$, $+\mathrm{SR}$, $\mathrm{N}$, and $-\mathrm{SR}$ [Fig.~\ref{fig:geometry}(a)]. Parity acts as a rotation by $\pi$ in this plane, mapping the two normal sectors onto each other and exchanging the superradiant ones. Consequently, parity-symmetric fluctuations populate the $\pm\mathrm{SR}$ phases equally~\cite{Baumann2011}, while their anisotropy controls the relative populations of the $\mathrm{N}$ and $\pm\mathrm{SR}$ phases without shifting the mean initial configuration.
	
	For spin-coherent initial states with the cavity in vacuum, the even-mode amplitude $c_2$ changes sign near the MF basin boundaries away from the inverted pole [Fig.~\ref{fig:geometry}(b)]. Its zero contour corresponds to the population-matching condition $p_{\rm N}=\pi_{\rm N}$, rather than the classical separatrix or the equal-population contour $p_{\rm N}=1/2$, as encountered for the switching mode of a Kerr resonator~\cite{Seibold2026Operational}. Since $\pi_{\rm N}>1/2$, the zero contour is displaced toward the basin of the $\mathrm{N}$ phase at each finite-$N$ basin interface, except near the inverted pole, where the interfaces meet. Unlike $\hat\rho_\uparrow$, spin-coherent preparations tilted away from the inverted pole generally break parity symmetry and excite the odd mode as well. Nevertheless, a small angular displacement $\theta$ from the inverted pole modifies $c_2$ only at order $\theta^2$.
	
	Introducing a complex coordinate $z$ in the unstable plane, the linearized MF dynamics reads $\partial_t z=(\lambda_u+i\omega_u)z$, describing an exponentially growing fluctuation along a logarithmic spiral. Initial quantum fluctuations and accumulated loss noise define an effective Gaussian seed $z_\infty$ with covariance $V_u$ (End Matter), whose initial cavity contribution can be controlled by squeezing. The linearized deterministic dynamics conserves the spiral phase $\Psi=\arg(z)-\nu\ln|z|$, with $\nu=\omega_u/\lambda_u$. The full MF flow associates a sector $S_a$ of $\Psi$ with each attractor, yielding the linear-noise selection fractions $f_a^{\rm lin}=\int_{S_a}P(\Psi)\,d\Psi$, where $P(\Psi)$ is the spiral-phase distribution of the seed. For isotropic fluctuations ($V_u\propto\mathds{1}$), $\Psi$ is uniformly distributed, yielding $f_a^{\rm lin}=|S_a|/(2\pi)$. At $N=12$, the initial state $\hat\rho_\uparrow$ yields nearly isotropic fluctuations, with $f_{\rm N}^{\rm lin}=0.58$ close to the geometric fraction $|S_{\rm N}|/(2\pi)=0.57$. Squeezing the initial cavity vacuum by $\zeta^*(12)$, which cancels $c_2$ (see below), modifies $V_u$ and enhances the anisotropy of the fluctuations, thereby reducing $f_{\rm N}^{\rm lin}$ to $0.44$ without altering the MF basin geometry.

	\begin{figure}[t]
		\centering
		\includegraphics[width=\columnwidth]{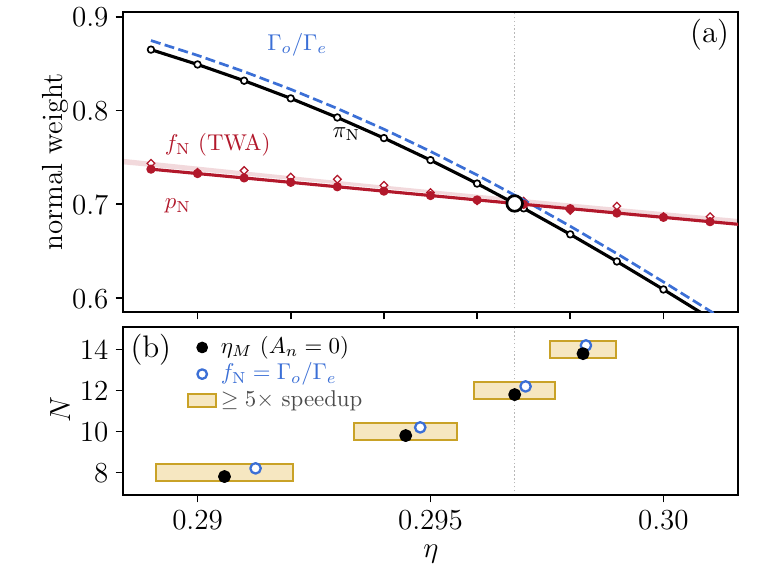}
		\caption{
        \textit{Population matching by coupling control.}
        (a) Selected and stationary normal-phase populations $p_{\rm N}$ and $\pi_{\rm N}$, decay-rate ratio $\Gamma_o/\Gamma_e$, and TWA fraction $f_{\rm N}$ ($2\sigma$ linear-fit band) for the inverted preparation $\hat\rho_\uparrow$ at $N=12$; circle: population-matching coupling $\eta_M(12)$.
        (b) Population-matching coupling $\eta_M(N)$, determined by the zero of the slow-mode amplitude $A_n$ in the photon-number relaxation (filled symbols), and estimated from the crossings $f_{\rm N}=\Gamma_o/\Gamma_e$ (open circles). Shaded regions: coupling windows yielding at least a fivefold relaxation speedup to $d=10^{-2}$, obtained from the slow-tail model.
        }
		\label{fig:coupling}
	\end{figure}
    
	At fixed coupling and squeezing, both the initial fluctuation amplitudes and the loss noise scale as $N^{-1/2}$, while the MF flow remains independent of $N$. The Gaussian seed can thus be written as $z_\infty=N^{-1/2}\xi$, where the distribution of $\xi$ is independent of $N$. As $N$ increases, the smaller fluctuations take longer to reach the nonlinear regime, with an additional escape time $t_{\rm esc}\simeq\ln(N)/(2\lambda_u)$~\cite{Haake1981,Bakhtin2008}, accumulating an additional rotation $\omega_ut_{\rm esc}$. Consequently, the spiral phase shifts as $\Psi(z_\infty)=\Psi(\xi)+(\nu/2)\ln(N)$. For anisotropic, parity-symmetric fluctuations, this results in selection fractions periodic in $\ln(N)$, with period $2\pi/|\nu|$ when the second angular harmonic is nonzero (End Matter). At $\eta=0.30$, where $\nu=0.61$, this corresponds to $\Delta\log_{10}(N)\simeq4.5$. Within the truncated-Wigner approximation (TWA)~\cite{Polkovnikov2010,Huber2021}, we compute $f_a$ as the fraction of trajectories that first reach attractor $a$. For fixed squeezing $\zeta^*(12)$, the TWA results agree with the linear-noise prediction within $0.01$ over $512\leq N\leq10^6$, covering approximately three quarters of a period [Fig.~\ref{fig:geometry}(c)]. Remarkably, the semiclassical phase populations need not converge in the thermodynamic limit, reminiscent of the cycling of exit distributions near unstable periodic orbits~\cite{Maier1996,Berglund2004,Berglund2014}. The system sizes accessible to exact quantum calculations ($N\leq16$), however, do not reach this regime.
	
	At $\eta=0.30$, the TWA fractions $f_{\rm N}$ agree with the exact spectral weights $p_{\rm N}$ within $0.008$ for vacuum preparations at $N=8$--16 and within $0.018$ for the squeezed preparations considered at $N=12$--16. In contrast, the linear-noise predictions deviate from the exact weights by up to $0.17$ at $N\leq16$. Thus, while linear-noise theory captures the physical mechanism and its asymptotic size dependence, TWA provides quantitative estimates of the selected populations at finite $N$. Establishing exact population matching, however, requires the full Liouvillian, since the third-order derivatives neglected in TWA can modify the stationary populations $\pi_{\rm N}$ at leading order~\cite{Seibold2026Selection}.
	
	\emph{Population matching by coupling control.}---For the inverted
	vacuum preparation at $N=12$, increasing $\eta$ from $0.29$ to
	$0.30$ changes the stationary weight $\pi_{\rm N}$ about five times
	as much as the selected weight $p_{\rm N}$, because $\pi_{\rm N}$ is
	set by activated switching rates~\cite{Marthaler2006}, $p_{\rm N}$
	by the fast departure from the inverted configuration. Coupling
	control thus primarily shifts the target population, and the
	crossing $p_{\rm N}=\pi_{\rm N}$ defines $\eta_M$
	[Fig.~\ref{fig:coupling}(a)]. At $\eta_M(N)$
	[Fig.~\ref{fig:coupling}(b)], the speedup to
	$d=10^{-3}$ grows from $11$-fold to $75$-fold over $N=8$--14
	[Fig.~\ref{fig:concept}(e), inset]. The settling time of $\hat\rho_\uparrow$, set by
	$\Gamma_{\rm fast}$, grows only from $37$ to $57\,\kappa^{-1}$,
	whereas the ground-state time follows $1/\Gamma_e$ and roughly
	doubles per two additional atoms.
	
	The crossing can be predicted without left eigenoperators. Let $h$
	be the rate from either superradiant phase to N, $q$ the rate from
	N to each superradiant phase, and $w$ the direct rate between the
	superradiant phases. This parity-symmetric three-phase rate
	model~\cite{Macieszczak2021,Seibold2026Operational} gives $\Gamma_e=h+2q$, $\Gamma_o=h+2w$, and
	$\pi_{\rm N}=\Gamma_o/\Gamma_e-2w/\Gamma_e$ (End Matter). Direct
	switching is rare, $0<2w/\Gamma_e\le0.018$ at $\eta_M(N)$ for
	$N=8$--14. Neglecting it and approximating
	$p_{\rm N}$ by the TWA fraction $f_{\rm N}$ yields
	\begin{equation}
		f_{\rm N}\simeq\frac{\Gamma_o}{\Gamma_e}.
		\label{eq:spectral_criterion}
	\end{equation}
	Both rates can be read from stationary output
	correlations~\cite{Dykman1990,Fink2018}. The crossing of $f_{\rm N}$
	and $\Gamma_o/\Gamma_e$ [Fig.~\ref{fig:coupling}(a)] lies inside the
	fivefold-speedup window to $d=10^{-2}$ for $N=8$--14 [Fig.~\ref{fig:coupling}(b)].
	
	For a parity-even observable $\hat O$, the slow contribution to its
	relaxation is $\Tr(\hat O\hat r_2)c_2e^{-\Gamma_et}$. The signed
	photon-number amplitude $A_n=\Tr(\hat n\hat r_2)c_2$ therefore
	locates $\eta_M$ through its zero crossing, without reconstructing
	$\hat\ell_2$~\cite{Seibold2026Operational} [Fig.~\ref{fig:coupling}(b)]. Exact cancellation is not
	required: a fivefold speedup to $d=10^{-2}$
	($10^{-3}$) at $N=12$ survives coupling errors
	$|\eta-\eta_M|\lesssim9\times10^{-4}$
	($1.4\times10^{-4}$). Because
	$\partial_\eta\ln[\pi_{\rm N}/(1-\pi_{\rm N})]$ grows in proportion
	to $N$, this window narrows roughly as $1/N$.
	
	\begin{figure}[t]
		\centering
		\includegraphics[width=\columnwidth]{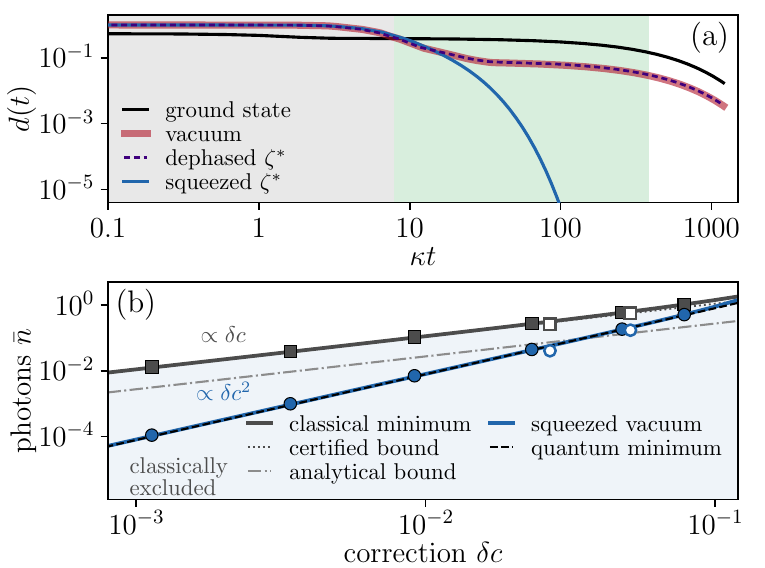}
		\caption{
    	Quantum control at fixed dynamics and photon cost. (a) $d(t)$
    	at $N=12$, $\eta=0.30$ for the atomic ground state
    	$\hat\rho_\downarrow$, the inverted vacuum $\hat\rho_\uparrow$
    	(broad) and the cancelling squeeze $\zeta^*$ with (purple dashed) and without complete Fock-basis dephasing; shading as in Fig.~\ref{fig:concept}. 
        (b) Minimum initial photon number versus the correction
    	$\delta c$. Lines: fixed Liouvillian ($N=12$, $\eta=0.30$) for
    	squeezed vacuum, quantum (dashed) and classical optima, the
    	classical bound certified at finite Fock cutoff (dotted,
    	close to the classical optimum; shaded below: no classical
    	state for this Liouvillian) and the analytical bound $\delta c/(\sqrt2M_Q+C_\perp)$ (dash-dotted, End Matter).
    	Symbols: complete cancellation, $\delta c=|c_\uparrow(\eta)|$,
    	each at its own Liouvillian, classical optimum (squares) and
    	squeezed vacuum (circles); filled: $N=12$ at six couplings
    	between $\eta_M(12)$ and $0.30$; open: $N=14$, 16 at $\eta=0.30$.
		}
		\label{fig:squeeze}
	\end{figure}

	
\emph{Quantum control at fixed dynamics.}---Changing the coupling
changes the dynamics. To match the populations at fixed
Liouvillian, we shape the initial fluctuations instead. At $\eta=0.30$ and $N=12$, the inverted vacuum
preparation selects $p_{\rm N}=0.69$, exceeding the stationary
weight $\pi_{\rm N}=0.61$. We prepare
$\hat\rho_\zeta=\hat S(\zeta)\hat\rho_\uparrow
\hat S^\dagger(\zeta)$, with
$\hat S(\zeta)=\exp[(\bar\zeta\hat a^2-\zeta\hat a^{\dagger2})/2]$
and $\zeta=re^{i\varphi}$.
The cancelling squeeze of minimum magnitude,
$\zeta^*=r^*e^{i\varphi^*}$, has $20r^*\log_{10}(e)=5.76$, $3.49$,
and $1.74$\,dB for $N=12$, 14, and 16, decreasing as the
vacuum population mismatch $p_{\rm N}-\pi_{\rm N}$ shrinks.
At $N=12$, cancellation requires an initial mean cavity
occupation of $\bar n=\sinh^2(r^*)=0.51$.
The squeezed preparation reaches $d=10^{-3}$ at $\kappa t=54$,
whereas the inverted vacuum preparation retains the slow
relaxation tail [Fig.~\ref{fig:squeeze}(a)].

Equation~\eqref{eq:spectral_criterion} with TWA fractions predicts
the cancelling angle within $0.017\pi$ for $N=12-16$.
Errors in the squeezing strength restore $c_2$ at first order, errors in the angle only at second order (End Matter).
At $N=12$, a fivefold speedup to $d=10^{-2}$ ($10^{-3}$) holds over
$2.96$\,dB ($0.46$\,dB) in squeezing strength and
$0.37\pi$ ($0.10\pi$) in squeezing angle around
$\zeta^*$.


\emph{Role of Fock coherences.}---Completely dephasing the
cancelling squeezed state in the Fock basis keeps its
photon-number distribution but restores the slow tail [purple dashed in
Fig.~\ref{fig:squeeze}(a)]; the dephased and vacuum preparations
reach $d=10^{-2}$ at $\kappa t=813$ and $793$.
Dephasing sets $\langle\hat a^2\rangle=0$ and removes the squeezing
anisotropy of the initial cavity covariance. The dephased state is still nonclassical (End Matter)~\cite{Kiesel2009}, so optical nonclassicality alone does not cancel the slow mode.

Parity explains this. At fixed atomic inversion,
$c_2=\Tr(\hat L_\uparrow\hat\rho_{\rm cav})$ for every cavity state $\hat\rho_{\rm cav}$,
with the parity-even conditional left operator
$\hat L_\uparrow=\langle j,j|\hat\ell_2|j,j\rangle$,
$L_{mn}=\langle m|\hat L_\uparrow|n\rangle$ and $c_\uparrow=L_{00}$.
Up to terms of order $\bar n=\Tr(\hat n\hat\rho_{\rm cav})$, only
vacuum--even-Fock coherences change $c_2$:
$c_2-c_\uparrow=2\sum_{k\ge1}\ReOp(L_{0,2k}\rho_{2k,0})+O(\bar n)$
(End Matter). Coherent states reach them only at order $\bar n$, because parity
removes the term linear in $\alpha$ from
$\mathcal E(\alpha)=\langle\alpha|\hat L_\uparrow|\alpha\rangle$, so
$\mathcal E(\alpha)-c_\uparrow=O(|\alpha|^2)$. A weakly squeezed
vacuum carries $\rho_{20}\simeq-\zeta/\sqrt2$ at $\bar n\simeq r^2$
and responds at order $\sqrt{\bar n}$,
$c_2-c_\uparrow\simeq-\sqrt2\,\ReOp(L_{02}\zeta)$.

\emph{Quantum advantage in photon cost.}---Let
$\delta c=-s(c_2-c_\uparrow)>0$, $s=\operatorname{sgn}(c_\uparrow)$,
be a correction toward cancellation at fixed Liouvillian. Over all
cavity states, Cauchy--Schwarz bounds the coherence term by
$\sqrt2M_Q\sqrt{\bar n}$, with $M_Q^2=\sum_{k\ge1}|L_{0,2k}|^2/k$,
and a weak superposition of the vacuum with even Fock states attains
this bound at leading order. Every classical state, a mixture of coherent states with
Glauber--Sudarshan $P\ge0$~\cite{Glauber1963,Sudarshan1963,Korbicz2005}, obeys
$\delta c\le K^*\bar n$ with
$K^*=\sup_{\alpha\ne0}\{-s[\mathcal E(\alpha)-c_\uparrow]/|\alpha|^2\}$ (End Matter).
For the computed Dicke operators, weak parity-symmetric coherent pairs
have a limiting efficiency within $0.2\%$ of $K^*$.
For bounded $\hat L_\uparrow$, $M_Q>0$ and $K^*>0$, the minimum
photon costs are (End Matter)
\begin{equation}
    \bar n_{\rm Q}^{\min}\simeq\frac{\delta c^2}{2M_Q^2},
    \qquad
    \bar n_{\rm cl}^{\min}\simeq\frac{\delta c}{K^*},
    \label{eq:photon_cost}
\end{equation}
so their ratio $K^*\delta c/(2M_Q^2)$ vanishes as $\delta c\to0$.
At $N=12$, $\eta=0.30$, phase-optimized squeezed vacuum has
$\bar n_{\rm sq}\simeq\delta c^2/(2|L_{02}|^2)$ and requires $3.5\%$
more photons than the quantum optimum as $\delta c\to0$.

For complete cancellation at $\eta=0.30$, the best classical states
need $2.0$, $3.3$ and $6.3$ times the photons of the cancelling
squeezed vacuum for $N=12$, 14 and 16; a bound certified for the computed
finite-cutoff operators gives at least $1.68$, $2.94$ and $5.99$ for every
classical state (End Matter). The ratio grows with $N$ because
$\eta_M(N)$ approaches $0.30$, so that $|c_\uparrow|$ shrinks.
Across couplings, $\delta c=|c_\uparrow|\propto|\eta-\eta_M|$ near
a simple root. If $M_Q$ and $K^*$ stay finite and nonzero there,
Eq.~\eqref{eq:photon_cost} gives quadratic and linear costs of
complete cancellation; fits over six couplings at $N=12$ give
exponents $1.99$ and $1.03$ [Fig.~\ref{fig:squeeze}(b),
symbols]. The advantage concerns only the
initial cavity occupation: parity-symmetrized spin rotations cancel
$c_2$ with the cavity in vacuum.
	
\emph{Conclusion.}---Rare switching need not limit relaxation near a dissipative phase transition. By shaping the initial quantum fluctuations, the metastable phases can form directly with their stationary populations, eliminating the need for slow redistribution. In the unbalanced open Dicke model, this control is enabled by the alternating basin sectors in the unstable plane of the fully inverted configuration.

The quantum advantage in photon cost originates from a stationary point of the coherent-state excitation map, here enforced by parity symmetry. Coherent displacements modify the slow-mode amplitude only at second order, whereas quantum states can exploit coherences between the vacuum and even Fock states, as in two-photon absorption of squeezed light~\cite{GeaBanacloche1989}. Consequently, at fixed atomic inversion, the minimum photon cost scales quadratically with the desired correction for quantum states but linearly for classical states. Away from stationary points of the excitation map, the two scaling exponents coincide.

In cavity realizations~\cite{Baden2014,Zhang2017,Zhang2018}, the sign change of the slow component of the photon-number relaxation provides an experimentally accessible signature of population matching for few atoms. More generally, whenever competing basins meet along multiple unstable directions, shaping the initial fluctuations offers a route to controlling relaxation without altering the underlying dynamics.

\emph{Acknowledgments---}
K.S. gratefully acknowledges financial support from the Deutsche Forschungsgemeinschaft (DFG, German Research Foundation) through the Heisenberg Programme (Project No.~449653034) and SFB 1432 (Project No.~425217212).
S.R. was funded by the Deutsche Forschungsgemeinschaft (DFG) under Germany's Excellence Strategy, Cluster of Excellence Matter and Light for Quantum Computing, ML4Q (No.~390534769), and through the DFG Collaborative Research Center CRC~185 OSCAR (No.~277625399).

\FloatBarrier
\bibliography{refs_PRL}
	
\section*{End Matter}
\setcounter{equation}{0}
\renewcommand{\theequation}{E\arabic{equation}}
	
\emph{Spiral-phase distribution.}---Let $A_u$ be the linear drift on the unstable plane and $B_u\,dW/\sqrt N$ the projected cavity-loss noise, with $dW$ a vector of independent Wiener increments. At $\eta=0.30$, the unstable and stable Jacobian eigenvalues of the inverted point are $(1.69\pm1.04 i)\kappa$ and $(-2.19\pm1.04 i)\kappa$; the four sum to $-\kappa$. For centered Gaussian initial fluctuations independent of the loss noise, the solution in the growing frame converges to a Gaussian seed $z_\infty$ with covariance
	\begin{equation}
		V_u=\frac1N\left[\widetilde V_0+\int_0^\infty e^{-A_us}B_u B_u^{\rm T}e^{-A_u^{\rm T}s}\,ds\right],
		\label{eq:transport}
	\end{equation}
	where $\widetilde V_0/N$ is the projected initial covariance. We use coordinates $(\ReOp(z),\ImOp(z))$ in which the drift is a dilation and rotation, $\partial_tz=(\lambda_u+i\omega_u)z$; isotropy means a covariance proportional to the identity in these coordinates, and the anisotropy is $\varepsilon=|\mathbb E[z_\infty^2]|/\mathbb E[|z_\infty|^2]$. For the spiral phase $\Psi$ modulo $2\pi$, let $\chi_k=\mathbb E[e^{ik\Psi(z_\infty)}]$ and $F_a(k)=\int_{S_a}e^{-ik\Psi}d\Psi/(2\pi)$. The linear-noise fractions are
	\begin{equation}
		f_a^{\rm lin}=\frac{|S_a|}{2\pi}+2\sum_{k\ge1}\ReOp(\chi_kF_a(k)).
		\label{eq:fourier}
	\end{equation}
	With $C$ the seed covariance in the dilation--rotation coordinates, the radial Gaussian integral gives
	\begin{equation}
		\chi_k=\frac{\Gamma(1-ik\nu/2)}{4\pi\sqrt{\det(C)}}
		\int_0^{2\pi}e^{ik\theta}
		\left(\frac{2}{\bm u_\theta^{\rm T}C^{-1}\bm u_\theta}\right)^{1-ik\nu/2}d\theta ,
	\end{equation}
	where $\bm u_\theta=(\cos(\theta),\sin(\theta))^{\rm T}$. Inversion symmetry $z_\infty\mapsto-z_\infty$ removes odd harmonics. By the scaling $z_\infty=N^{-1/2}\xi$ of the text, the $k$th harmonic acquires the phase $k\nu\ln(N)/2$. For fixed sectors, $\nu\ne0$ and nonzero contributing harmonics, the fundamental period in $\ln(N)$ is $4\pi/(g_{\rm h}|\nu|)$, where $g_{\rm h}$ is the greatest common divisor of the contributing harmonic indices. The nonzero $k=2$ harmonic gives $g_{\rm h}=2$ for the squeezed Dicke example. If all nonconstant contributions vanish, the fractions do not depend on $N$. The sectors follow from continuing outgoing trajectories from the linear region under the full deterministic mean-field dynamics.
	
	\emph{Three-phase rate model.}---With the rates $h$, $q$ and $w$ defined in the text, the parity-symmetric generator has the even and odd relaxation rates $\Gamma_e=h+2q$ and $\Gamma_o=h+2w$ and the stationary normal weight $\pi_{\rm N}=h/(h+2q)=(\Gamma_o-2w)/\Gamma_e$. Hence $\Gamma_o/\Gamma_e-\pi_{\rm N}=2w/\Gamma_e$, which vanishes without direct inter-superradiant switching.
	
	\emph{Robustness of the squeezed preparation.}---Near a regular cancellation contour in the $\zeta$ plane, $c_2\simeq|\nabla_\zeta c_2|d_\perp$, where $d_\perp$ is the signed distance from the contour. The minimum-cost squeeze $\zeta^*$ minimizes $|\zeta|$ on the contour, so at a regular interior optimum its radial direction is normal to the contour and $\partial_\varphi c_2|_{\zeta^*}=0$. Radial errors therefore change $c_2$ at first order; angular errors change it at second order or higher.
	
	\emph{The dephased state is nonclassical.}---Removing all Fock coherences of the cancelling squeezed vacuum leaves only even Fock states, so its one-photon population vanishes, $p_1=0$, while $\bar n>0$. Any state with Glauber--Sudarshan $P\ge0$ has $p_1=\int P(\alpha)|\alpha|^2e^{-|\alpha|^2}d^2\alpha$, and $p_1=0$ forces $P=\delta^2(\alpha)$, i.e., the vacuum. The dephased state therefore has no nonnegative $P$ representation.
	
	\emph{Minimum quantum cost.}---At fixed atomic inversion and Liouvillian, parity twirling preserves both the initial photon number and the even overlap. With $s$ and $\delta c$ as in the text, Hermitian $\hat L_\uparrow$, $\hat P_\perp=\mathds 1-|0\rangle\langle0|$, $L_{mn}=\langle m|\hat L_\uparrow|n\rangle$ and $\rho_{mn}=\langle m|\hat\rho_{\rm cav}|n\rangle$,
	\begin{align}
		c_2-c_\uparrow={}&2\ReOp\Bigl(\sum_{k\ge1}L_{0k}\rho_{k0}\Bigr)\nonumber\\
		&+\Tr\!\left[\hat P_\perp(\hat L_\uparrow-L_{00}\mathds 1)\hat P_\perp\hat\rho_{\rm cav}\right].
	\end{align}
	Parity implies $L_{0k}=0$ for odd $k$. Positivity gives $|\rho_{k0}|^2\le\rho_{kk}$ and $1-\rho_{00}\le\bar n$. By Cauchy--Schwarz, the first term has magnitude at most $\sqrt2M_Q\sqrt{\bar n}$, with $M_Q^2=2\sum_{k\ge1}|L_{0k}|^2/k$. For bounded $\hat L_\uparrow$, the second has magnitude at most $C_\perp\bar n$, with $C_\perp=\|\hat P_\perp(\hat L_\uparrow-L_{00}\mathds 1)\hat P_\perp\|$. Boundedness is sufficient but not necessary: the quadratic-form bound $-C_q\hat n\le\hat P_\perp(\hat L_\uparrow-L_{00}\mathds 1)\hat P_\perp\le C_q\hat n$ bounds the second term by $C_q\bar n$ as well, provided also $0<M_Q<\infty$ on the form domain. In either case $\delta c\le\sqrt2M_Q\sqrt{\bar n}+C\bar n$ with $C=C_\perp$ or $C_q$, which gives the leading lower bound $\bar n\ge\delta c^2/(2M_Q^2)[1-O(\delta c)]$ for $M_Q>0$. For Fock-diagonal states the first term vanishes, so $\delta c\le C\bar n$. Every state with $P\ge0$ has $|\rho_{k0}|\le\gamma_k\bar n$ for $k\ge2$ ($\gamma_2=1/\sqrt2$), so a response of order $\sqrt{\bar n}$ needs nonclassical coherence.
	
	The normalized vector proportional to $|0\rangle-s\epsilon\sum_{k\ge1}L_{k0}|k\rangle/k$, with $\epsilon>0$, gives $\delta c=\epsilon M_Q^2+O(\epsilon^2)$ and $\bar n=\epsilon^2M_Q^2/2+O(\epsilon^4)$. It attains the leading lower bound as $\epsilon\to0$, so $\bar n_{\rm Q}^{\min}=\delta c^2/(2M_Q^2)[1+O(\delta c)]$. The finite-cutoff quantum minimum at each prescribed correction is computed by semidefinite optimization.
	
	\emph{Minimum classical cost.}---For the same correction direction, define $g_s(\alpha)=-s[\mathcal E(\alpha)-L_{00}]$. Every classical mixture with nonnegative Glauber--Sudarshan measure $dP(\alpha)$ obeys $\delta c=\int g_s(\alpha)\,dP(\alpha)$ and $\bar n=\int|\alpha|^2\,dP(\alpha)$. The pointwise inequality $g_s(\alpha)\le K^*|\alpha|^2$, with $K^*=\sup_{\alpha\ne0}g_s(\alpha)/|\alpha|^2$, gives $\bar n_{\rm cl}\ge\delta c/K^*$ for $K^*>0$. An analytical bound follows from the quantum one: for a coherent state with $x=|\alpha|^2$, Cauchy--Schwarz with $|\rho_{k0}|^2=e^{-2x}x^k/k!$ gives $|2\sum_kL_{0k}\rho_{k0}|\le\sqrt2M_Qe^{-x}\sqrt{x\sinh(x)}\le\sqrt2M_Qx$, and the excited-sector term is at most $C_\perp x$. Hence $K^*\le\sqrt2M_Q+C_\perp$, which equals $0.37$ at $N=12$, $\eta=0.30$ (certified: $0.0914\le K^*\le0.0916$). With this bound alone, squeezed vacuum needs fewer photons than any classical state for $\delta c\le0.031$, i.e., up to $40\%$ of $|c_\uparrow|$.
	
	The bound is attained asymptotically. The parity-invariant mixture $(1-p)|0\rangle\langle0|+(p/2)(|\alpha\rangle\langle\alpha|+|{-\alpha}\rangle\langle{-\alpha}|)$ has $\delta c=p\,g_s(\alpha)$ and $\bar n=p|\alpha|^2$, since $g_s$ is even and $g_s(0)=0$. For fixed $\alpha$ with $g_s(\alpha)>0$, $p=\delta c/g_s(\alpha)\le1$ holds for small $\delta c$ and gives $\bar n=\delta c\,|\alpha|^2/g_s(\alpha)$. Choosing $g_s(\alpha)/|\alpha|^2$ arbitrarily close to $K^*$ yields $\bar n_{\rm cl}^{\min}=(\delta c/K^*)[1+o(1)]$ as $\delta c\to0$, whether or not the supremum is attained. For the Dicke operators, a scan finds it approached only as $\alpha\to0$, so that a single weak coherent pair is the classical optimum; its limiting efficiency $K_0$ lies within $0.2\%$ of $K^*$ (below). The small-amplitude response is $g_s(\alpha)=-s[\Delta_1|\alpha|^2+\sqrt2\,\ReOp(L_{02}\alpha^2)]+O(|\alpha|^4)$ with $\Delta_1=L_{11}-L_{00}$. Maximizing over the coherent-state phase gives the limiting efficiency
	\begin{equation}
		K_0=\sqrt2|L_{02}|-s\Delta_1.
	\end{equation}
	The certificate takes $\hat B=-s(\hat L_\uparrow-c_\uparrow\mathds 1)$ at each cutoff, extended by zero beyond it, so that $g_s(\alpha)=\langle\alpha|\hat B|\alpha\rangle$ for genuine coherent states and $B_{00}=0$. Parity then makes $g_s(\alpha)/|\alpha|^2$ a polynomial in $|\alpha|$ times $e^{-|\alpha|^2}$, $\pi$-periodic in $\arg(\alpha)$; its limit at $\alpha=0$ depends on $\arg(\alpha)$, so it is regular in polar, not Cartesian, coordinates. It is at most $G/|\alpha|^2$, with $G$ the largest eigenvalue of $\hat B$, and adaptive polar cells with derivative bounds cover the remaining disc. This certifies $K_0\le K^*\le1.002K_0$ at every tested cutoff. Only the convergence of $\hat L_\uparrow$ in the cutoff remains numerical. Reversing the correction changes the diagonal contribution to $K_0$, which explains the larger classical efficiency found below $\eta_M$.
	
	\emph{Geometry of the squeezing efficiency.}---By parity, the coherent excitation map $\mathcal E(\alpha)=\langle\alpha|\hat L_\uparrow|\alpha\rangle$ is even under $(x,p)\mapsto(-x,-p)$, with $\alpha=(x+ip)/\sqrt{2}$. Expanding the coherent state about the vacuum gives
	\begin{equation}
		\mathcal E(\alpha)=c_\uparrow+\Delta_1|\alpha|^2+\sqrt{2}\ReOp(L_{02}\alpha^2)+O(|\alpha|^4).
	\end{equation}
	Its Hessian in $(x,p)$ at the vacuum is
	\begin{equation}
		H_{\mathcal E}=
		\begin{pmatrix}
			\Delta_1+\sqrt{2}\ReOp(L_{02}) & -\sqrt{2}\ImOp(L_{02})\\
			-\sqrt{2}\ImOp(L_{02}) & \Delta_1-\sqrt{2}\ReOp(L_{02})
		\end{pmatrix},
	\end{equation}
	with eigenvalues $h_\pm=\Delta_1\pm\sqrt{2}|L_{02}|$. For a weakly squeezed vacuum with covariance $V_\zeta=\mathds 1/2+\delta V$, Gaussian averaging of the Weyl symbol of $\hat L_\uparrow$, whose average over the Wigner function of $|\alpha\rangle$ is $\mathcal E(\alpha)$, gives
	\begin{equation}
		c_2(\hat\rho_\zeta)-c_\uparrow=\frac{1}{2}\Tr(H_{\mathcal E}\delta V)+O(r^2).
	\end{equation}
	At fixed squeezing strength $r$, the maximal overlap correction is $r(h_+-h_-)/2+O(r^2)$. With $\bar n=\sinh^2(r)\simeq r^2$, this yields $\bar n_{\rm sq}\simeq4\delta c^2/(h_+-h_-)^2$. The optimal infinitesimal classical displacement efficiency is $K_0=\lambda_{\max}(-sH_{\mathcal E})$. The global classical efficiency $K^*$ can exceed this local value.
	
\end{document}